\documentclass[twocolumn]{aastex701} 

\usepackage{hyperref}
\usepackage{tablefootnote}
\usepackage{amsmath} 
\usepackage{subcaption}
\usepackage{graphicx}
\usepackage{amssymb} 
\usepackage{enumitem}

\newcommand{\new}[1]{{\color{purple}#1}}
\renewcommand{\new}[1]{#1}

\shorttitle{\new{A Search for Additional Transits in GO~8155}}
\shortauthors{Kotten et al.}

\begin{document}
\title{Storms are Brewing in Orion: \new{A Search for Additional Transiting Companions to Young Substellar Hosts in JWST Monitoring of the ONC}}

\author[orcid=0009-0008-5864-9415]{Brooke Kotten}
\altaffiliation{NSF Graduate Research Fellow}
\affiliation{Department of Astronomy, University of Michigan, Ann Arbor, MI 48109, USA}
\email{bkotten@umich.edu}  

\author[0000-0002-8399-472X]{Madyson G. Barber}
\email{madysonb@live.unc.edu}
\altaffiliation{NSF Graduate Research Fellow}
\affiliation{Department of Physics and Astronomy, The University of North Carolina at Chapel Hill, Chapel Hill, NC 27599-3255, USA}

\author[0000-0002-9521-9798]{Mary Anne Limbach}
\email{mlimbach@umich.edu}
\affiliation{Department of Astronomy, University of Michigan, Ann Arbor, MI 48109, USA}

\author[0000-0003-3980-7808]{Yao Tang}
\affiliation{Department of Astronomy and Astrophysics, University of California, Santa Cruz, Santa Cruz, CA 95064, USA}
\email{ytang62@ucsc.edu}

\author[0000-0001-7246-5438]{Andrew Vanderburg}
\email{avanderburg@cfa.harvard.edu}
\affiliation{Center for Astrophysics, Harvard \& Smithsonian, 60 Garden Street, Cambridge, MA 02138, USA}

\author[0009-0004-7835-3356]{Matson Garza}
\email{matgarza@mit.edu}
\affiliation{Center for Astrophysics, Harvard \& Smithsonian, 60 Garden Street, Cambridge, MA 02138, USA}

\author[0000-0003-3008-1975]{Mikayla J. Wilson}\altaffiliation{NSF Graduate Research Fellow}
\affiliation{Department of Astronomy and Astrophysics, University of California, Santa Cruz, Santa Cruz, CA 95064, USA}
\email[]{mijawils@ucsc.edu}

\author[0000-0001-8943-9148]{Reza Ashtari}
\affiliation{Johns Hopkins APL, 11100 Johns Hopkins Rd, Laurel, MD 20723, USA}
\email{reza.ashtari@jhuapl.edu}

\author[0000-0003-3654-1602]{Andrew W. Mann}
\affiliation{Department of Physics and Astronomy, The University of North Carolina at Chapel Hill, Chapel Hill, NC 27599-3255, USA}
\email{awmann@unc.edu} 

\author[0009-0002-2901-8661]{Kaylee Barrera}
\email{kbarrera@fas.harvard.edu}
\altaffiliation{NSF Graduate Research Fellow}
\affiliation{Center for Astrophysics, Harvard \& Smithsonian, 60 Garden Street, Cambridge, MA 02138, USA}

\author[0000-0002-0140-4475]{Aster G. Barry-Taylor}
\altaffiliation{Fannie and John Hertz Foundation Fellow}
\affiliation{Department of Astronomy, University of Michigan, Ann Arbor, MI 48109, USA}
\email{agtaylor@umich.edu}

\author[0000-0003-1863-4960]{Matthew De Furio}
\affiliation{Department of Astronomy, The University of Texas at Austin, 2515 Speedway, Stop C1400, Austin, TX 78712, USA}
\email{defurio@utexas.edu}

\author[0000-0002-9843-4354]{Jonathan J. Fortney}
\affiliation{Department of Astronomy and Astrophysics, University of California, Santa Cruz, Santa Cruz, CA 95064, USA}
\email{jfortney@ucsc.edu}

\author[0000-0003-4557-414X]{Kyle Franson}
\altaffiliation{NHFP Sagan Fellow}
\affiliation{Department of Astronomy \& Astrophysics, University of California, Santa Cruz, Santa Cruz, CA 95064, USA}
\affiliation{Department of Astronomy, University of Michigan, Ann Arbor, MI 48109, USA}
\email{kfranson@ucsc.edu}

\author[orcid=0009-0000-5553-3291]{Maggie Ju}
\affiliation{Department of Physics, University of Wisconsin--Madison, 1150 University Avenue Madison, WI 53706, USA}
\affiliation{Wisconsin Center for Origins Research, University of Wisconsin--Madison, 475 N Charter St, Madison, WI 53706, USA}
\email{mju22@wisc.edu}

\author[0000-0003-2015-5029]{Allison M. McCarthy}
\affiliation{School of Physics, Trinity College Dublin, The University of Dublin, Dublin 2, Ireland}
\email{mccara45@tcd.ie}

\author[orcid=0000-0001-7493-7419]{Melinda Soares-Furtado}
\affiliation{Department of Physics, University of Wisconsin--Madison, 1150 University Avenue Madison, WI 53706, USA}
\affiliation{Wisconsin Center for Origins Research, University of Wisconsin--Madison, 475 N Charter St, Madison, WI 53706, USA}
\affiliation{Department of Astronomy,  University of Wisconsin--Madison, 475 N.~Charter St., Madison, WI 53706, USA}
\email{mmsoares@wisc.edu}

\author[0000-0001-6098-3924]{Andrew J. Skemer}
\affiliation{Department of Astronomy and Astrophysics, University of California, Santa Cruz, Santa Cruz, CA 95064, USA}
\email[]{askemer@ucsc.edu}

\author[0000-0002-7352-7941]{Kevin B. Stevenson}
\affiliation{Johns Hopkins APL, 11100 Johns Hopkins Rd, Laurel, MD 20723, USA}
\email{Kevin.Stevenson@jhuapl.edu }

\author[0000-0003-0489-1528]{Johanna M. Vos}
\affiliation{School of Physics, Trinity College Dublin, The University of Dublin, Dublin 2, Ireland}
\email{johanna.vos@tcd.ie}

\begin{abstract}

Despite the large population of confirmed transiting exoplanets, currently there are no known transiting planets younger than 3\,Myr. Moreover, no transiting companions to substellar hosts have been discovered. 
\new{However, the discovery of the STORM~58 transiting exomoon candidates in the JWST NIRCam light curves of the Orion Nebula Cluster (ONC) suggests that transit searches can be extended} to younger, lower-mass hosts than previously explored. \new{
Here we conduct a transit search of over one hundred substellar light curves obtained through GO~8155 to identify additional transit-like signals. We visually identify about a dozen plausible single transit-like events, though we find none nearly as compelling as the STORM~58 transits. We detect no signals consistent with eclipsing binary brown dwarfs or planets. We then conduct a statistical test on the visually-identified signals and find that only three are significant at the $>5\sigma$ level.}
Extensive followup \new{would be} required to determine whether the transit\new{-like} events occur periodically, thereby distinguishing transiting companions from \new{false positive scenarios}. 
\new{This search of the largest sample yet examined at these ages and host masses will work towards constraining the occurrence rate of short-period companions around low-mass 2--100 $M_{\mathrm{Jup}}$ hosts. While robust constraints of the occurrence rate of smaller companions requires follow-up to determine the false-positive rate, our nondetection of eclipsing substellar binaries within this sample already constrains the binary occurrence rate to $<9\%$ (95.45\% confidence) for near-equal-mass binaries with orbital periods $<3$ days.}

\end{abstract}



\section{Introduction}
\label{sec:intro}

Young transiting planets provide direct probes to the formation and evolutionary processes that govern the architectures seen in mature systems. The discovery of especially young systems ($\lesssim$50\,Myr) has aided in testing theories of planet formation \citep[e.g.,][]{Lee2014,Rogers2024, Rogers2025}, provided targets for follow-up studies probing infant atmospheres \citep[e.g,][]{Thao2024, Feinstein2024, Barat2025_jwst}, and enabled statistical studies comparing young and mature transiting populations \citep[e.g.,][]{Fernandes2023,2024AJ....167..210V}. This population of infant transiting systems is limited; only 16 systems are known \citep[e.g.,][]{THYME, Vach2025, Alves2025_ngts33} with only one $<$5\,Myr \citep[TIDYE-1\,b, at 3\,Myr;][]{Barber2024Natur}.

To further probe this young transiting population, it is beneficial to obtain long time-series observations of young star-forming regions. This technique can provide light curves for a large number of objects, including both stars and young, self-luminous, substellar\footnote{Substellar is defined here as below the hydrogen burning mass limit of $\sim0.075\,M_\odot$, or $78.5\,M_{\mathrm{Jup}}$, \citep{2023A&A...671A.119C}.} worlds, while the region is still densely packed enough to fit within the field of view of space-based infrared instruments \citep{2023PASP..135a4401L, Narayan_2026}.
Young substellar objects that are still bright from formation, as well as nearby older substellar worlds, enable searches for transiting satellite companions as they pass in front of their hosts
 \citep{Heller_2016, 2022AJ....163..253T, 2022AJ....164..252T, Limbach2021, Limbach2024AJ}. 
These substellar objects and their transiting companions can bridge the gap between low mass star system demographics \citep[e.g., TRAPPIST-1;][]{2017Natur.542..456G} and the Solar System moons, which may have similar compact, multi-companion architectures \citep{2013AJ....146..122K}. The majority (99\%) 
of known exoplanets orbit stars in the 0.1--3\,M$_\odot$ host-mass regime \citep{2025PSJ.....6..186C} 
and thus substellar object companion detections would enable the first test of predicted occurrence rates within the substellar host-mass regime, 
potentially clarifying discrepancies between predicted occurrence rates and system properties \citep[e.g.][]{Canup2006, 2015ApJ...806..181H, Barr01102016,2017MNRAS.464.2687H, Limbach2024AJ, Miguel_2016, 2018MNRAS.475.1347M, 2018MNRAS.480.4355C, 2020A&A...633A..93R, 2020MNRAS.499.1023I, cilibrasi2020nbody, 2022NatCo..13..568N}. Individual studies of substellar objects, particularly those near the opacity-limited fragmentation mass \citep{2006A&A...458..817W,2009MNRAS.392..590B} 
and their companions could potentially also constrain host formation (in-situ vs ejection) via satellite orbital separations and compositional differences \citep{2024arXiv240601492S}. 

Beyond young stars and brown dwarfs, these surveys also monitor planetary mass worlds, enabling searches for transiting exomoons. Previous studies show that the James Webb Space Telescope (JWST) can be sensitive to transiting companions as small as Io, even in the light curves of variable hosts \citep{2025ApJ...992L..16H, 2025AJ....170..357W, 2026AJ....172..167K}. The discovery of the first exomoon would pave the way for studies into worlds that may be more diverse than the current census of planets \citep[see][]{Ashtari2026}.

Detections of extremely young companions using such surveys also allow us to understand the formation pathways and initial conditions that shape the exoplanet population. For example, detecting planets in close proximity to their stars via the transit method at an extremely young age suggests that they either formed there or migrated to close-in orbits very quickly \citep{Lee2014,2018ARA&A..56..175D,Barber2024Natur}.
Conversely, a dearth of close-in transiting planets relative to the occurrence rates inferred for mature main-sequence systems would suggest that at least some planets migrate inward only at later times \citep{2018ARA&A..56..175D, 2025AJ....169..208F}.
\new{Testing these scenarios requires sufficiently large surveys to constrain the occurrence rate of close-in planets as a function of age, extending to extremely young systems. Such searches also reveal the binary fraction of hosts in the population \citep{2011AJ....141...83P, 2016AJ....151...68K,2022ApJS..258...16P}}

Planetary evolutionary calculations are also highly sensitive to post-formation entropies, which are poorly constrained and depend on the accretion history and the efficiency with which accretion energy is radiated away. Different assumptions can produce dramatically different radii, luminosities, and temperatures at young ages \citep{2007ApJ...655..541M,2012ApJ...745..174S, 2014MNRAS.437.1378M}.
Detecting and characterizing planets at extremely young ages, as well as measuring their occurrence rates relative to more mature populations, is \new{also} critical for constraining initial conditions and testing models of planetary contraction and atmospheric loss \citep{2024AJ....167..210V, 2025AJ....169..208F}.

Moreover, these extremely young companions may illuminate the earliest stages of terrestrial-planet evolution. Models suggest that proto-Earth may have accreted an optically thick primordial H/He envelope and been inflated to $\sim10$ times its modern radius during the first Myr \citep{Hayashi1979,2016ApJ...817..107O,2026arXiv260614646T,Vanderburg2026}. Observations of such young proto-terrestrial worlds, particularly if their masses and atmospheres can be characterized, could constrain the masses and thermal structures of primordial envelopes, their interactions with magma oceans, and the atmospheric-loss pathways that help establish the volatile inventories, oxidation states, and surface conditions of rocky planets \citep{2018E&PSL.498..418O, 2023Natur.616..306Y, 2026arXiv260614646T}.
For all of these reasons, detecting a larger population of companions at ages $\lesssim3\,{\rm Myr}$ could substantially advance our understanding of both the broader exoplanet population and the earliest evolution of Earth-like worlds.

With the capability to enable all of these science cases, JWST GO~8155 conducted a survey of hundreds of targets with masses as low as $2\,M_{\mathrm{Jup}}$ in the Orion Nebula Cluster \new{(ONC)} \citep{Limbach2026}. The high precision sensitivity of \new{this survey} enabled a search for transiting companions across two orders of magnitude in host mass\new{, which led to the discovery of high signal-to-noise transits in the light curve of a $\sim$ 8 $M_{\mathrm{Jup}}$ planet called STORM 58 \citep{Ashtari2026}. The signals are astrophysical and the current best interpretation of the available data support a system of three transiting exomoons \citep{Vanderburg2026}. } \new{Here, we report on the results of our search for transits in the remaining sample of substellar objects with JWST light curves with the goal of identifying transit-like signals that may warrant future followup and placing constraints on occurrence rates where possible.}
This {\it Letter} is laid out as follows. Section~\ref{sec:observations} summarizes the data, host properties, and membership. Section~\ref{sec:methods} describes the transit search, \new{fits, and the significance test}. The \new{fits and significance test results} are presented in Section~\ref{sec:results}, \new{where we also place constraints on the the occurrence rate of short-orbit substellar binaries}. In Section~\ref{sec:discussion}, we interpret the 
\new{results of our search}. We present our conclusions in Section~\ref{sec:conclusions}.

\section{Data}
\label{sec:observations}

The {\it Storms are Brewing in the ONC} JWST GO~8155 program \citep{2025jwst.prop.8155L} performed NIRCam time-series monitoring between September 24--28, 2025 of the Orion Nebula Cluster and yielded over a hundred light curves of unsaturated (sub)stellar sources ($d=390$\,pc, age $\sim$0.5-2\,Myr; source masses $>2\,M_{\mathrm{Jup}}$). 
The program consisted of two 18-hour NIRCam full-field time series observations (which we refer to as two visits), separated by a $\sim$29.5-hour gap. A field of $128''\times128''$ was viewed with the F250M longwave filter ($2.412-2.595\,\mathrm{\mu} m$) and one quadrant of that area was simultaneously viewed in the F162M shortwave filter ($1.542-1.713\,\mathrm{\mu} m$). 
Additional information on the observational procedures can be found in \citet{Limbach2026}. Multiple \new{methods of light curve creation} were carried out with this dataset, but this Letter uses the light curves from the \texttt{OMG} pipeline described in Section 3.2 of \citet{Limbach2026} unless specified otherwise. \new{This pipeline is based on well established methods \citep{2014PASP..126..948V, Vanderburg2016ApJS, 2019ApJ...881L..19V} that have been used extensively over the last decade to produce light curves from space telescope data.}

\subsection{Host properties}
\label{sec:hosts}
\begin{figure}
    \centering
    \includegraphics[width=0.95\linewidth]{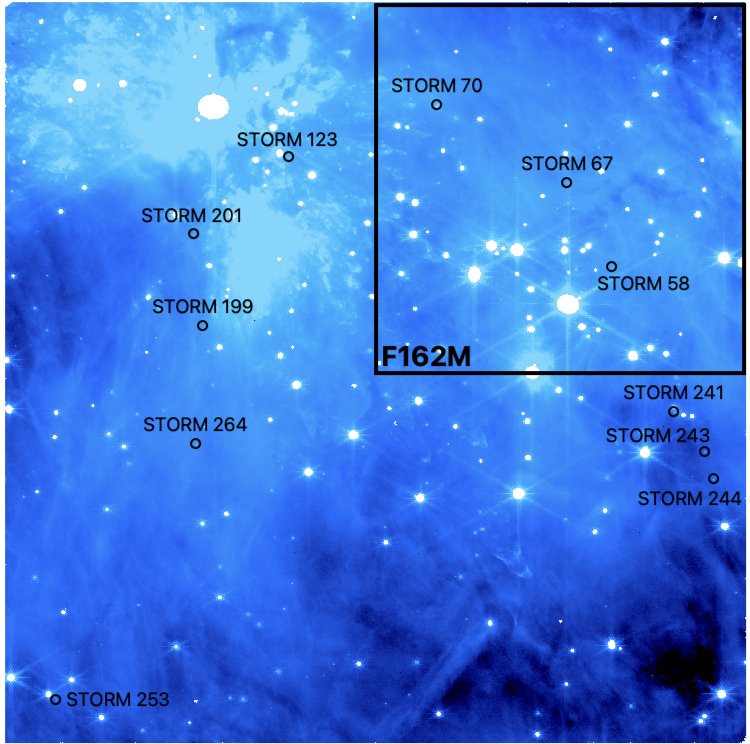}
    \caption{A single-frame image of the NIRCam/F250M data with the smaller F162M footprint overlaid. The objects \new{discussed in detail in this paper are circled}.}
    \label{fig:large_field}
\end{figure}

A single-frame image of the NIRCam/F250M observations is shown in Figure \ref{fig:large_field}. The systems \new{discussed in this paper} (including STORM 58 presented in \citealt{Ashtari2026} and \citealt{Vanderburg2026}) are circled and labeled in black.
The properties of the host objects in our sample were determined with photometric retrievals coupled with evolutionary models, a process described in detail in \citet{Limbach2026}. \new{For the lowest-mass object discussed in detail in this paper, STORM 58, a more accurate mass and radius considering infrared excess can be found in \citet{Vanderburg2026}}. \new{The sample of (sub)stellar objects examined in this {\it Letter} ranges from masses of about 2-100\,$M_{\mathrm{Jup}}$. 
At ages of 0.5--2\,Myr \citep{Limbach2026}, substellar objects have undergone little contraction and therefore retain large radii (2-10\,$R_{\mathrm{Jup}}$) characteristic of the earliest stages of evolution. }
\new{ONC membership is likely for all our sources, taking into account the high source density in this region \citep{Limbach2026, Franson2026}}, spectral energy distribution (SED) derived parameters, and youth indicators such as rotational modulation \citep{McCarthy2026} and dipper activity \citep{Garza2026}. 

\section{Methods: transit identification, fits, \new{and significance}}
\label{sec:methods}
\new{We search the light curves from the GO 8155 program for transit events by flagging transit-like events by eye and then conducting a matched filter test to determine their statistical significance.}

\subsection{Transit-like Event Identification}

The transit search was carried out visually as a part of the larger light curve classification process described in Section~4 of \citet{Limbach2026}. Visual searches for transit events are \new{an established method for transit identification \citep[e.g.][]{2012ApJ...754..129S,2012MNRAS.419.2900F,2013ApJS..204...24B,2016ApJ...822....2U,2019ApJ...885L..12D,2021MNRAS.501.4669E} and can be especially helpful to identify single transits \citep[e.g.][]{2016ApJ...822....2U, 2017AJ....153..180S, 2022PASP..134g4401K,2026ApJ...997L..38V}.}
The selection of visually \new{interesting} signals from the GO 8155 light curves have short durations atypical of the atmospheric variability expected on young substellar objects \new{\citep[including spots;][]{2019ApJ...876..127Z, Vanderburg2026}}, ingress and egress slopes that appear symmetrical \new{(though exceptions are made in cases of underlying variability and events with ingress or egress outside the observation interval)}, and events that stand out as outliers when compared to the typical variability displayed in both visits for that object.

\new{Eight team members of our collaboration visually examined the light curves in our sample to classify their morphologies. The classifications included identification of flares, dippers, rotational/quasi-periodic variability, transits systematic errors, and lightcurves with no detected features \cite[the methods are described in more detail in][]{Limbach2026}. Many light curves were flagged with multiple morphologies, and some light curves were flagged for a given morphology only by a subset of the 8 team members conducting inspections. For transits, we retained the transit-like events that were flagged by the majority of our collaboration for further statistical analysis.}

\new{We visually identified thirteen such events in the light curves of ten host objects; their light curves with shaded regions of interest can be found in Appendix \ref{appendix}.} Four additional transit events associated with the STORM 58 system, \new{some of which} are detected at substantially higher SNR and statistical significance, are analyzed separately by \citet{Ashtari2026} and \citet{Vanderburg2026}. \new{During visual inspection, the transits in the STORM~58 light curve were flagged immediately and independently by all inspectors as transit-like events. The STORM~58 light curve has low-level variability (1-2\%), with the four transit candidate events being much more prominent and larger in amplitude (2-10\%). Our visual inspectors found that, in contrast, other transit-like events flagged in our sample were smaller in amplitude ($\sim$1\%) than the underlying host variability amplitude (generally 1-10\%). During visual inspection, we also noted that there were no large-amplitude transit-like events that could be produced by eclipsing substellar binaries, even though we would have been highly sensitive to such systems; we did detect one known eclipsing binary in the stellar light curve sample \citep[see][]{Limbach2026}.}

Once a transit-like event was identified, its host's physical properties were measured \citep{Limbach2026} and the target was verified visually to be a point source in F250M (see Figure 1 from \citealt{Garza2026} for a selection of cutouts). We note that STORM 70 appears to be an extended source in both F250M and F162M and is likely a proplyd, but we keep the object in our analysis as its light curve behaves similarly to other point sources within the sample, despite the extended nature. 

The resulting \new{visually identified} transit candidate signals were \new{also identified in an independent light curve extraction pipeline to ensure that the signals were not artifacts of a particular pipeline.} \new{The primary light curves we use in our analysis come from the \texttt{OMG} pipeline \citep{Limbach2026}. We compared these light curves with independently-reduced light curves from other pipelines to increase our confidence that the identified signals were astrophysical. } 
Seven hosts (STORMs 70, 123, 201, 243, 244, 253, and 264) \new{had light curves created from the} \texttt{Eureka!} aperture photometry pipeline as described in Section~2.1 of \citet{Ashtari2026}. 
The transit signals from these light curves were consistent in shape and depth between \texttt{OMG} and \texttt{Eureka!}. 
Three hosts (STORMs 67, 199, 241) benefited from synthetic PSF fitting and were reduced by fitting the images with \texttt{stPSF} models and recording the amplitude in each image as described in \citet{Garza2026}, where again the transit signal remained present and consistent when compared to the \texttt{OMG} pipeline. 
Although multiple reductions cannot confirm the astrophysical origin of the signals, they reduce the likelihood that the signals arise from reduction-specific artifacts.
The other analyses in this series indicate that astrophysical false positives \citep[especially dipper activity producing transit-like features,][]{Vanderburg2026} are more plausible than instrumental artifacts. 

\subsection{Transit Fits}
\label{subsec:fits}

We determined transit parameters for each candidate event by fitting the light curve with a \texttt{batman} transit model \citep{2015PASP..127.1161K} and a Gaussian Process (GP) using \texttt{celerite2} \citep{celerite1, celerite2} to model the host variability. For the GP, we used a simple harmonic oscillator kernel described by the GP period ($P_{GP}$), amplitude ($\sigma_{GP}$), and decay timescale ($\tau_{GP}$). Regardless of which visit the transit-event occurred in, the GP model was fit to both visits. 
For each transit, we fit for the radius ratio ($R_{satellite}/R_{host}$), impact parameter ($b$), orbital period ($P$), and transit midpoint ($T_0$). We locked the host density ($\rho/\rho_*$) to the median value from the mass and radius reported in \citet{Limbach2026} and assumed a circular orbit (eccentricity locked to 0). For the systems with multiple candidates (STORMs 201 and 264), we fit for the GP and each candidate simultaneously. For the systems observed in two band-passes (STORMs 67 and 70), we fit each filter with common transit, $P_{GP}$, and $\tau_{GP}$ parameters, but allowed the transit depth and $\sigma_{GP}$ to vary between filters.
Although planetary transits of stars are generally achromatic (to first order) in mature systems, here the systems are extremely young and IR excess \new{ may cause this typical assumption to break down. Specifically, wavelength dependent transit dilution in systems with IR excess emission can produce shallower transit depths at longer wavelengths \citep{Vanderburg2026}.} 

Most parameters evolved with only physical limitations. For the period, we applied a window function prior that rejected solutions that placed a second signal (full or partial) during the observations but allowed one within the data gap. We additionally placed wide Gaussian priors on $T_0$ and the transit duration based on visual inspections of the event (typically $\pm$30-min). These priors ultimately prevented the transit model from drifting from the target candidate and, for multi-transiting systems, bouncing between candidates. 

To account for limb-darkening, we locked the quadratic coefficients to values calculated from the Exoplanet Characterization ToolKit v1.2.6 \citep{2021zndo...4556063B} utilizing PHOENIX model atmospheres \citep{2013A&A...553A...6H}. For each host object, the $T_{eff}$ from \citet{Limbach2026}, a $\log (g)$ of 3.5\,dex, and [Fe/H]=0 was input for the NIRCam F250M band-pass. Allowing the limb darkening coefficients to change with prior ranges of 0.1 on either side did not influence the resulting fits, so the values were fixed for the final transit fit calculations.

We fit each system in an MCMC framework using \texttt{emcee} \citep{2013PASP..125..306F} with 100 walkers for 50,000 steps and a 20\% burn-in. We report the radius ratio, duration, and midpoint in Table \ref{tab:parameters} \new{for the statistically significant events}. Locking the host density allowed the period and impact parameter to characterize the transit duration and shape, but because the true uncertainties on the host densities are large and not accounted for in the fit, the calculated orbital periods are uncertain. More clearly, the orbital periods are artificially constrained because we fix stellar density, and thus we choose to report the transit duration rather than the period and impact parameters. 

\begin{figure*}
    \centering
    \includegraphics[width=\linewidth]{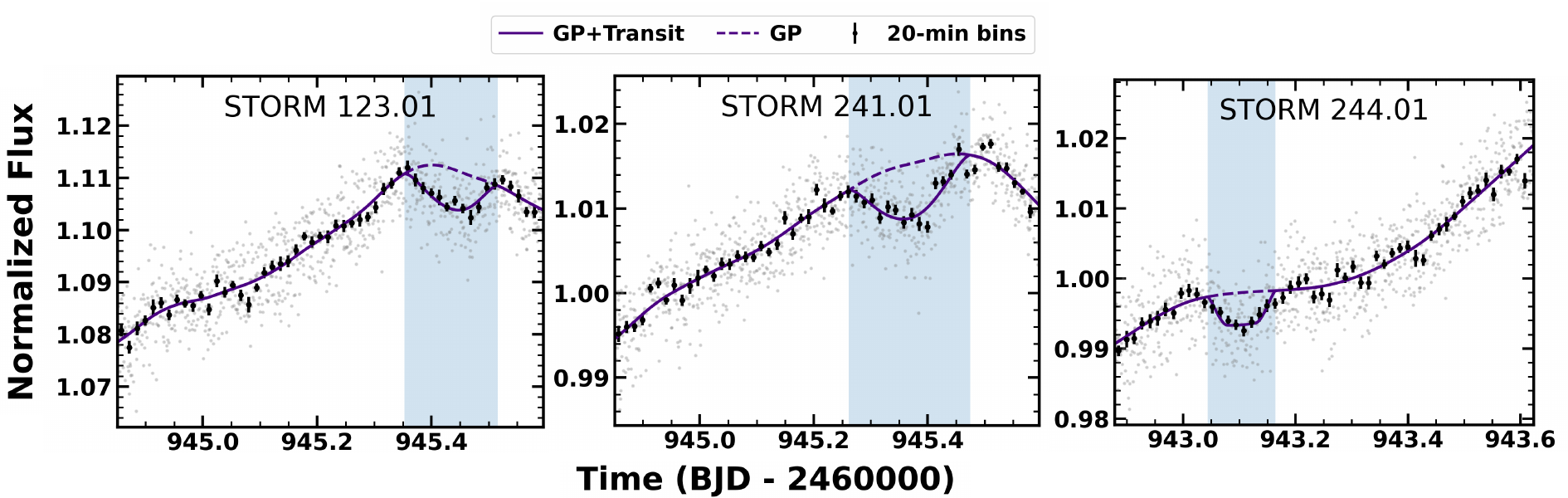}
    \caption{F250M JWST photometry (gray), binned to 20-min intervals (black) for clarity, of the STORM transit candidates observed in F250M. The best-fit GP model (dashed lines) and GP+transit model (solid lines) are shown and the transit duration is highlighted for each candidate (shaded regions). Only the visit containing the transit event is displayed, though flux offsets are preserved from Visit 1 to 2.}
    \label{fig:transits}
\end{figure*}

\begin{figure*}
    \centering
    \includegraphics[width=0.85\linewidth]{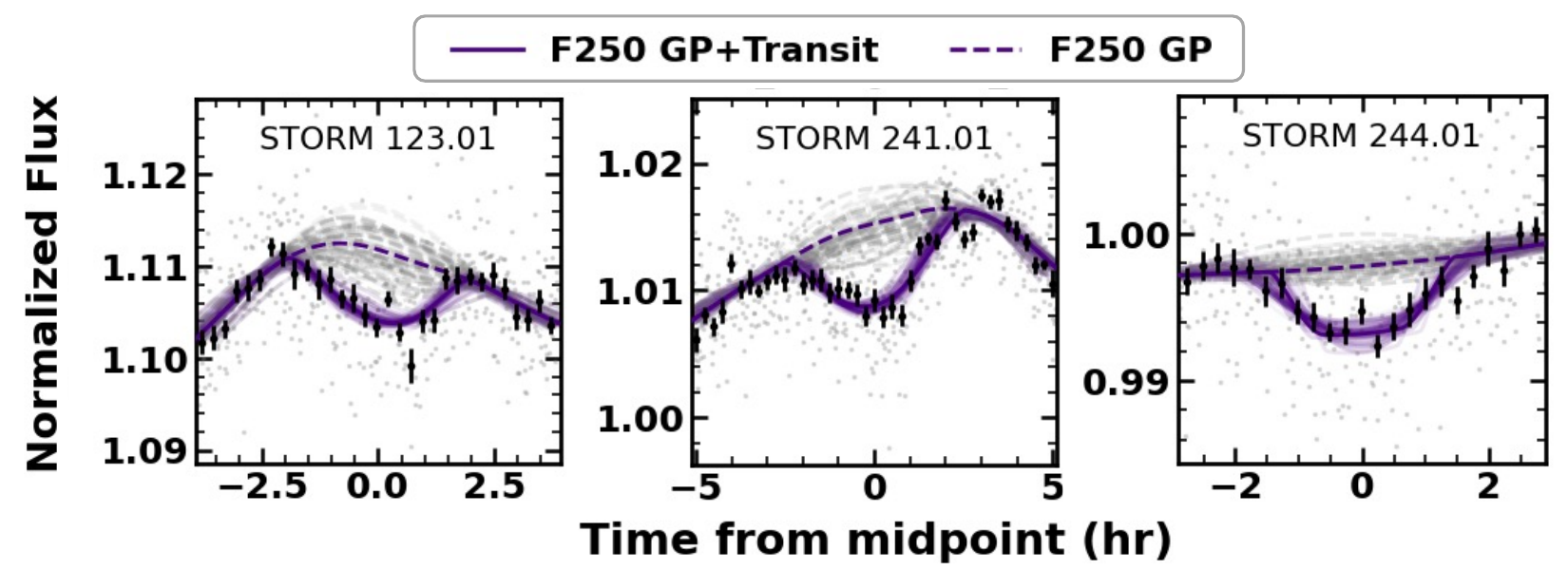}
    \caption{JWST photometry (gray), binned to 15-minute intervals (black) of STORM targets with candidate secondary companions, zoomed to the location of the transit. We show the best-fit GP (dashed colored) and GP+transit (solid colored) as the opaque lines. 50 random transit fits pulled from the posterior are shown as the translucent colored solid lines with the gray translucent dashed lines showing the corresponding GP-only models.}
    \label{fig:zoomed_transits}
\end{figure*}

We note that the \new{visually identified} candidate signals presented here are generally weaker and occur in light curves with variability amplitudes comparable to the candidate transit depths, whereas the STORM~58 transit events have larger amplitudes than the underlying host variability \citep{Ashtari2026}. In that work, we conducted a \new{match-filtering test to determine the significance of the transit events in the STORM~58 light curve. That test found that the transits were statistically significant at the 6.3$\sigma$, 10.0$\sigma$ and 23.8$\sigma$ for moon candidates i, ii and iii, respectively, where the moon i significance is the combined significance of the two moon i transit events. In the next section, we implement the same test to determine the statistical significance of the additional events we flagged with a visual inspection.} 

\subsection{\new{Matched Filter Detection Significance}}
\new{While visual identification was used here to identify transit-like signals, a robust statistical test is required to determine if any of these events are statistically significant. This program's light curves are 36 hours total and the host objects are young and variable. To account for this stochastic variability and time correlated red noise, we perform a matched filter analysis to measure the significance of the visually identified transit-like events in the context of their light curves. A low significance will indicate that the identified event is similar to other noise or variability present in the light curve and thus not significant. A high significance value will mean that an event of the duration and shape of the identified transit stands out against the underlying source variability and background noise. }
\new{The methods in this analysis have traditionally been performed on Kepler and TESS light curves \citep{2002ApJ...564..495J,2023ApJ...944L..35G}. We adapt these methods for this paper, following a similar procedure to the one used for the STORM 58 events described in Section 7.1 of \citet{Ashtari2026}. }

\new{For STORMs 67 and 70 that were observed in two bands, we perform the analysis for each band. We find that the significance test results of STORM 67 and 70 remain the same (not reaching SNR values $>5\sigma$) for a F162M matched-filter analysis, and we adopt the values from the F250M light curve for consistency when comparing to the other sources in our sample. STORMs 201 and 264 have multiple visually flagged transit-like features, so we subtract off all other transit-like events except the one of interest; the subtracted transit models were those fitted in Section \ref{subsec:fits}. Following the method in \cite{Ashtari2026}, a  spline\footnote{\url{https://github.com/avanderburg/keplersplinev2}} is fit to the light curve. A key parameter in this analysis is the ``break point spacing,'' which controls the aggression of the spline. Taken to an extreme, a very short break-point spacing would allow the spline to perfectly model any variability, including transits, while a very long one would effectively provide no useful model of the variability. So some tuning is required for this to be a useful test. To decrease the possibility of finely-tuned optimal break-point solutions giving unrealistic signal-to-noise ratios, we performed the test with a broad range of break-point spacings. In general, we found that over reasonable ranges (somewhat larger than the measured transit duration, but much shorter than the observational baseline, typically around 0.2 days) the precise spacing of break-points did not significantly impact the signal-to-noise ratio we inferred. Of the hosts with significant transit events specifically, we find that STORMs 241 and 244 are not very sensitive to the choice in break point over the range we tested (SNRs remain above 5$\sigma$ regardless of break point choice), however we find that larger break point values for STORM 123 decrease the SNR of the flagged transit-like event to below 5$\sigma$ in some cases, making this event slightly less robust. 
We subtract the spline from the light curve so it is centered at zero. }

\new{Next, we use the transit model constructed in Section \ref{subsec:fits}, with the out-of-transit flux set to zero, to compute the matched filter response. At each data point (spaced every $\sim64$\,s), we compute the matched filter response as the dot product between the transit model and spline-subtracted light curve. The signal-to-noise ratio of each transit event is calculated by dividing the matched-filter response at the transit time by the standard deviation of the responses across the remaining light curve, excluding a window extending one transit duration on either side of the event. }

\section{Results}
\label{sec:results}

\new{
\subsection{Transit Candidate Events}}

\new{After analyzing all thirteen visually identified transit events, three host objects show significant transit-like events ($>5\sigma$) above the levels of noise in their light curves. STORMs 123, 241, and 244 have single transit-like events with matched filter significances of $6.8\sigma$, $5.2\sigma$, and $6.9\sigma$ respectively. The remaining events range from 0.5--4.2$\sigma$ with a mean SNR of $2.4\sigma$.
}
The broader program identified four more transit events in the light curve of a planetary mass host, STORM~58; these signals are validated and discussed in detail in \citet{Ashtari2026} and \citet{Vanderburg2026}. \new{
The lowest SNR detected moon candidate in the STORM~58 light curves \citep{Ashtari2026}, moon i,  has a statistical significance of 4.1$\sigma$ and 4.7$\sigma$ for its two transit events, which combines to a moon i signal detection of 6.3$\sigma$, similar to the three single-transit-like events presented here. Unlike STORM~58, the hosts of the transit-like events identified here have masses near the brown dwarf/stellar boundary, rather than in the planetary-mass regime. The secondary companions therefore represent exoplanet, rather than exomoon, candidates. }

\new{We show the best-fit transit models in Figure \ref{fig:transits} and zoomed in panels for the three events in Figure \ref{fig:zoomed_transits}.} Note the difference in start times between targets: the program executed two 18-hr visits and the transit events are distributed between the two; only the visit containing the transit is displayed. The relative flux offset between Visits 1 and 2 was preserved resulting in a normalized flux range offset from unity for transits occurring in Visit 2. Secondary companion radius estimates are reported in Table \ref{tab:parameters} along with the radius ratio, duration, midpoint, and the results of the signal significance calculation. To remain consistent throughout this work, we will interpret these events using the F250M derived transit depths, even though they may be underestimating the true companion radii if the cause of the chromaticity is dilution from IR excess in the system, similar to the STORM 58 system \citep{Vanderburg2026}. We note this unknown transit dilution factor as $f$ where needed in the remainder of this work.

\begin{deluxetable*}{lccc}
\tabletypesize{\scriptsize}
\tablecaption{\new{Transit fit posteriors for each secondary companion candidate.\label{tab:parameters}}}
\tablecolumns{4}
\tablehead{}
\startdata
\hline
&  STORM 123.01 & STORM 241.01 & STORM 244.01\\
\hline
\multicolumn{4}{l}{\textbf{Primary Object Parameters}:} \\
R.A. (deg) & 83.811315 & 83.823942 & 83.827224\\
Decl. (deg) & -5.376513& -5.394753 & -5.396594\\
$M_*$ Mass ($M_{Jup}$) &  $83.6^{+23.6}_{-49.0}$ & $76.7^{+11.6}_{-48.3}$ & $51.0^{+18.1}_{-35.1}$\\ 
$R_*$ Radius ($R_{Jup}$) &  $9.0^{+0.8}_{-4.3}$ & $8.5^{+0.4}_{-4.2}$ & $6.0^{+1.3}_{-2.8}$\\ 
\multicolumn{4}{l}{\textbf{Companion Parameters}:} \\
$T_0$ Transit midpoint (BJD-2460000) &  $945.4379^{+0.0071}_{-0.0069}$ & $945.3701^{+0.0069}_{-0.0068}$ & $943.1022^{+0.0064}_{-0.0061}$\\ 
$T_{dur}$ Transit duration (hr) &  $3.78^{+0.52}_{-0.49}$ & $4.28^{+0.76}_{-0.56}$ & $3.38^{+0.68}_{-0.64}$\\ 
Radius ratio ($R_{satellite}/R_{host}$) & $0.097^{+0.023}_{-0.020}$ & $0.087^{+0.016}_{-0.014}$  & $0.081^{+0.017}_{-0.014}$\\
$R_{sat}$ Radius ($R_{\oplus}$) &  $7.06^{+3.26}_{-3.38}$ & $5.77^{+2.35}_{-2.74}$ & $4.76^{+1.92}_{-1.82}$\\
Matched Filter SNR & 6.8 & 5.2 &6.9 \\
\hline
\hline
\enddata

\tablecomments{Uncertainties correspond to the 16th and 84th percentiles of the posterior distributions. \newline 
\vspace{-5mm}}
\end{deluxetable*}

\new{\subsection{Nondetection of binary eclipses around substellar hosts}}
\new{Given that we are sensitive to shallow transits, we should also be highly sensitive to binary eclipses, which would typically produce much deeper dips in the lightcurve. \new{Previous long baseline photometric surveys of stars have revealed a population of thousands of eclipsing binary stars \citep[e.g.][]{2011AJ....141...83P, 2016AJ....151...68K,2022ApJS..258...16P}, from which the field has extracted more accurate measurements of stellar masses and radii \citep[see][]{2010A&ARv..18...67T}. The vast majority of eclipsing binary systems contain stellar components, and only two brown dwarf-brown dwarf eclipsing binaries are known \citep{2006Natur.440..311S,2020NatAs...4..650T}.\footnote{\new{Of these, the first discovered eclipsing binary brown dwarf system, 2MASS J05352184–0546085 on a period of $\sim$10 days \citep{2006Natur.440..311S}, resides in the Orion Nebula Cluster but is outside the GO 8155 field of view.}} The study of binary substellar objects can constrain formation, evolution, and fundamental physical parameters \citep{2020NatAs...4..650T}.  
Surveys for binary brown dwarfs reveal a few spectroscopic binaries and have begun to place upper limits on the substellar binary fraction for tight orbit systems \citep[e.g.][]{2008MNRAS.385.2210M, 2015ApJ...808...12P, 2010ApJ...723..684B} and hint that the binary fraction may decline for lower masses \citep{2007ApJ...668..492A,2008MNRAS.385.2210M, 2008A&A...492..545J,2018MNRAS.479.2702F, 2026A&A...708A.218B}. 
But the binary fraction at the lowest substellar masses remains poorly constrained. }
}

\new{The GO 8155 survey of the ONC is the first to provide high precision timeseries observations for a large population ($>100$) of substellar worlds capable of detecting eclipsing substellar binaries into the planetary mass regime. 
Our light curves have high photometric precision with $<$5\% point-to-point scatter, corresponding to $<$0.7\% precision on hour timescales, enabling confident ($>10\sigma$) detection of deep ($\delta\geq10\%$) eclipses, even at the lowest end of our source mass range (2\,M$_{\rm Jup}$). However, even though we report a few statistically significant transit-like events, we did not detect any eclipsing binaries in this sample of substellar light curves.}\footnote{\new{We note that the three transit signals detected in the STORM 58 system have fitted radii consistent with substellar binaries, but the fact that they exist in a multi-candidate systems means that a binary planet would be dynamically unstable \citep{Vanderburg2026}. We therefore do not consider STORM 58 to be consistent with a substellar binary. We also note that a (previously discovered) binary involving a more massive star was detected among the saturated source light curves \citep[see][]{Limbach2026}.}} \new{In the next section, we use this non-detection to place the first constraints on the occurrence of short-period near-equal-mass binaries around planetary-mass hosts. }

\new{\subsection{Limits on the Fraction of Binary Substellar Objects}\label{binaryOccur}}
\new{Given that our dataset is sensitive to close-in binaries, we 
use the non-detection of eclipsing binaries to constrain the short-period (P=24--72\,hr) near-equal-mass binary fraction for substellar hosts.}

\new{\subsubsection{Determination of the Sample}\label{subsec:sample}}

\new{
We first determine the number of true substellar objects in our sample. Our observations include $\sim$250 light curves of unsaturated sources, but (a) some of the identified sources are not true sources, but rather clumps of dust or nebulosity and (b) a small fraction of the unsaturated sources are highly extincted stars, rather than of substellar mass.  

To address (a): The total number of true sources in our sample was estimated by examining the number of variable objects-- clumps of dust or nebulosity should not produce variable light curves. In \cite{McCarthy2026}, all unsaturated sources within the F162M quadrant of the full field of view were evaluated, and 31 of the 36 source in that regions were found to have variable light curves. Upon closer inspection of the five non-variable sources in that sample, several were likely dust clumps (extended, with no central source or variability detected), with the remaining sources too faint to detect variability. Thus, almost all flagged sources in our sample that do not exhibit variability are likely clumps of nebulosity rather than true sources. Assuming the high variability fraction is representative of true sources in the ONC, we estimate the total number of true unsaturated sources in our field of view by extending the methods of \citet{McCarthy2026}. We do this by fitting a GP and a flat line to each light curve, as described in \citet{McCarthy2026}, and require that the GP be favored over the flat line by a Bayes factor greater than 10 in at least one visit and in at least one band. We include sources meeting this criteria in our total source count. We find that 147 of the 250 sources meet this threshold. We note that there may be some genuine sources without detectable variability that were excluded from this count. However, because the aim of this section is only to establish an upper limit on the binary occurrence rate (given the lack of detections), excluding these sources from our count will only make this estimate more conservative.  Many of the sources in the dusty quadrant are thought to be dust clumps, as described in \citet{Limbach2026}, and their lack of detected variability is consistent with this interpretation. 

To address (b): The 147 variable sources may still contain some stellar sources, whereas we wish to include only substellar objects for this calculation. The first results released from the GO 8155 program do not contain mass estimates for every observed object. However, masses were estimated for a subset of the population. This subset was chosen based on field location (if it was included in the F162 quadrant of our F250 field of view) and variability type. The first selection of objects (field position) should randomly select objects regardless of mass, but the second selection (variability type) could potentially be biased to certain masses. We therefore compute the mass distributions separately for these to subsamples to determine if there is any mass bias in the second selection of objects. We find median masses, with 16th and 84th percentile ranges, of $19^{+22}_{-11}\,M_{\mathrm{Jup}}$ for sources in both F162M + F250M, where as it is slightly higher for the F250M only sources: $25^{+26}_{-15}\,M_{\mathrm{Jup}}$. Given the similar mass distributions, we assume that the 57 sources with estimated masses are approximately representative of the 147-source sample and adopt their mass distribution using all sources with measured masses (from Figure 7 of \citealt{Limbach2026}). This gives a median mass with 16th and 84th percentile range of $23.5^{+22.6}_{-15.3}\,M_{\mathrm{Jup}}$ if the stars are included or $20.0^{+16.9}_{-11.9}\,M_{\mathrm{Jup}}$ if they are excluded. About 9\% of the sample is likely lies above the stellar boundary. Applying this fraction to the 147 source sample gives a final number of true sources of substellar mass of 134.
}

\new{\subsubsection{Eclipse Probability}}

\new{
We next estimate a weighted average probability of detecting substellar binary eclipse event in our observations. It is assumed that we would have detected all events with depths $\geq10\%$.

\begin{enumerate}[label=\roman*.]
    \item As mass measurements are unavailable for some substellar objects in our sample, we calculate the average eclipse probability across a grid of object masses. The mass distribution of the unsaturated objects observed in the GO 8155 survey is plotted in a histogram in Figure 7 of \citet{Limbach2026} and described in detail in Section \ref{subsec:sample}.
    The histogram has ten bins spaced in log(mass) between 2 and 200 $M_{Jup}$. We utilize the histogram's central mass values in the first eight mass bins to create the mass grid, ignoring objects $>80\,M_{Jup}$. The corresponding radius values are found by interpolating the masses and radii from Table 2 in \citet{Limbach2026}. The primary and secondary bodies are assumed to have the same mass, radii, and brightness; as primary mass decreases, binary systems approach mass ratios near one in the substellar regime \citep{2007ApJ...668..492A,2018MNRAS.479.2702F}. These assumptions also result in identical primary and secondary eclipse events. 
    \item  For a given substellar mass bin value, we uniformly sample a grid of semi-major axes in log-space that correspond to orbital periods between 24 and 72 hours. For reference, a 72\,hr orbital period corresponds to equal-mass binary objects at about $\sim$0.01-0.02\,au separation in our mass range.
    \item For each object size and corresponding grid of semi major axes, we calculate the geometric probability of an eclipse, $p_{geo}$, for a binary on a circular orbit with equal mass, radius, and brightness. All possible, grazing and non-grazing, eclipsing equal-radius binary orbits would simply be $\frac{2R}{a}$, but we only assume completeness to configurations with eclipse depths over $10\%$. Following Equation 1 of \citet{2002ApJ...580L.171M} and \citet{Winn2010} for equal radius and equal brightness objects, configurations with depths over 10\% require the impact parameter to be $b\le1.374$ (assuming uniform surface brightness across the disk). Then, the geometric eclipse probability is
    \begin{equation}
        p_{geo} = \frac{1.374\,R}{a},
    \end{equation}
    where $R$ is object radius (same for the primary and secondary) and $a$ is semi major axis.
    \item Next we consider the probability of observing an eclipse event in the GO 8155 program, which executed two 18\,hr visits separated by a 29.5\,hr gap. Because we assume equal-mass, radius, and brightness systems with circular orbits, the primary and secondary eclipses are the same morphology and occur every $P/2$ hours. The probability that at least one eclipse mid-time falls within either visit is 
    \begin{equation}
        p_{obs} = \frac{2B-\text{max}(0, B-\alpha)-\text{max}(0, B+\alpha-\frac{P}{2})}{P/2}.
    \end{equation}
    This observation probability, $p_{obs}$, depends on the baseline length of the visits, $B=18$\,hr, the orbital period of the system, $P$, and $\alpha$, the point in the eclipse cycle where the second visit begins (where the first visit begins at 0\,hr). We define this as $\alpha = (47.5\,\text{hr}) \bmod (P/2)$; 47.5 hours is the start time of Visit 2, 18\,hr first visit $+$ 29.5\,hr gap.  
    \item The total detection probability is computed over the grid of orbital separations for each mass/radius bin:
    \begin{equation}
    \label{eq:1}
        p_{det}(R,a) = p_{geo}(R,a)\,p_{obs}(a).
    \end{equation}
    For each mass bin, we average this total detection probability over the sampled orbital separations. We then calculate the sample-weighted mean detection probability, weighting each mass bin by its fraction of objects in our survey (Figure 7 of \citealt{Limbach2026}). This yields a sample-weighted mean detection probability in our substellar sample of 24\% for the adopted short-period orbits and given our additional assumptions (for circular orbits, equal mass, radius, and brightness binaries with eclipse depths over $10\%$). 
\end{enumerate}

}

\new{\subsubsection{Upper Limits on the Substellar Binary Fraction}}

\new{
We use this mean detection probability to constrain an upper limit to the binary fraction ($f$) of our sample. 
Given we did not detect an eclipsing binary with depth $\delta\geq10\%$, we calculate the likelihood of zero detections in a sample of $N$ substellar objects assuming a binomial distribution:
\begin{equation}
    P(0\mid f) = (1-f \langle p_{det}\rangle)^N,
\end{equation} 
where $\langle p_{det}\rangle$ is the sample-weighted mean detection probability and $N$ is the number of true substellar sources in the sample. We use a uniform prior on the binary fraction, $\mathcal{U}(0,1)$, and set $N=134$. We normalize the resulting probability distribution and integrate the posterior distribution to determine the $1\sigma$ and $2\sigma$ upper limits. We constrain the substellar binary fraction of short period ($<72$\,hr) equal mass binaries on circular orbits to $f<9\%$ (95.45\% confidence interval) and $f<3\%$ (68.27\% confidence interval) weighted by the substellar mass distribution of our survey. 
}

\new{}
Previous substellar binary searches in star forming regions utilize high-resolution imaging and are sensitive to wide orbit ($\gtrsim5$--20\,au) companions. In the ONC, \citet{2022ApJ...925..112D} measures a binary fraction of $12\%$ for primaries down to $0.012\,M_\odot$ between 20 and 200\,au for a range of mass ratios. Observations of other star forming regions find binary fractions of 1 to 8 percent for wide orbit ($>7$\,au) companions to substellar and very-low-mass primaries \citep{2014ApJ...788...40T,2026A&A...708A.218B}. Imaging of field objects is sensitive to closer separations of a few au; the reported binary fractions decrease with spectral type and are $\sim20\%$ for late-M/L dwarfs \citep{2007ApJ...668..492A} to $\lesssim5$--8\% for T and Y dwarfs \citep{2018MNRAS.479.2702F, 2023MNRAS.526.1783F, 2014AJ....148..129A}. These analyses have been sensitive to substellar mass binaries, in some cases down to $\sim6\,M_{Jup}$ primaries \citep{2026A&A...708A.218B}, but are limited to much wider separations than those in this \emph{Letter}, where we are sensitive to $a\leq$0.02\,au. 

Among previous multiplicity surveys, only RV surveys have directly constrained binary fractions at comparable separations to our eclipsing substellar binary search-- \citet{2008MNRAS.385.2210M} places an upper limit of $7.5\%$ on spectroscopic binaries with $a\lesssim0.03$\,au for $\lesssim0.1\,M_\odot$ objects, and surveys extending to $\sim1$--3 \,au find tight binary fractions of a few to $\sim10\%$ \citep{2008A&A...492..545J, 2010ApJ...723..684B}. Our $2\sigma$ upper limit of 9\% for equal-mass companions at $a\leq0.02$\,au is consistent with these results, but extends the constraint to include planetary masses down to $2\,M_{Jup}$, where RV sensitivity has been limited to primaries above $30\,M_{Jup}$. 
Our estimated upper limit on the binary fraction sets a benchmark for future surveys sensitive to eclipsing substellar binaries (e.g. Rubin or Roman). Further transit surveys similar to this program, but of a larger sample, would be required to measure a robust occurrence rate (rather than just an upper limit) and constrain the occurrence of close-in substellar binaries as a function of mass, determining if the occurrence rate trends downward into the planetary-mass regime.

\section{Discussion}
\label{sec:discussion}

\subsection{Mass Estimates}
\label{subsec:m-r}
\new{For our three transit candidates, we note that the implied radius is rather large (comparable to Neptune-Saturn) despite the low-mass hosts. However, the large radii, at at this age, do not necessarily imply high mass companions. In this section, we discuss the plausible mass range of the objects if they are indeed transiting companions.}

While transiting secondaries are typically compared through readily inferred radii, during the formation phase, a newly born, gas-rich satellite can retain an extended atmosphere and therefore have a substantially larger radius than a more evolved companion of the same mass. For example, an Earth-mass core has a Bondi radius of $\sim9R_\oplus$ at an equilibrium temperature of 1000 K during the formation phase. Its radius is also expected to evolve rapidly with time.
When the surrounding disk disperses, the rapid decline in external confinement pressure drives the primordial envelope to undergo substantial mass loss on Myr timescales through a process known as boil-off \citep{Ikoma2012,2016ApJ...817..107O,Tang2024}. The strength of boil-off depends sensitively on the atmospheric temperature: hotter atmospheres have larger scale heights and therefore experience a more pronounced reduction in pressure between the planetary interior and the disk as the disk disperses, leading to more efficient mass loss. Because both the ages and orbital periods of the young satellite candidates are not well constrained, we present in this section a conservative, first-order estimate of their plausible mass ranges. Since radius evolves so rapidly at these young ages, even a precisely measured radius is not a good indicator of the underlying nature of the companion. Although the conversion to mass is highly model dependent and uncertain, mass provides a more physically meaningful quantity for comparing these objects across evolutionary stages. More clearly, given masses remain approximately constant after formation, they are a useful anchor to compare system properties across different ages. 

Similar to the analysis presented in \citep{Vanderburg2026}, we run a grid of planetary evolution models spanning masses of $0.1$-$20M_\oplus$ using the SEAMIST framework developed by \citet{2026arXiv260614646T}. The models self-consistently evolve the planetary radius and envelope mass under the combined effects of boil-off, photoevaporation, and thermal contraction. We record the planetary radius as a function of planetary mass (M-R relationship) at six representative ages, 0.1, 0.3, 0.5, 1.0, 3.0, and 10.0 Myr. This model grid extends beyond the age range expected for the hosts, e.g., $\sim$0.5-2\,Myr \citep{Limbach2026} because we expect the companion cooling ages of transit candidates in this sample to be even younger than their hosts \citep{Vanderburg2026}. Though the orbital periods for the candidate single-transit events remain unconstrained, we assume orbital periods of 1-5 days because the satellite candidates are expected to reside at relatively short orbital separations, as required for their high transit detection probability. This range is also consistent with the orbital periods of the moon candidates in the STORM 58 system \citep{Ashtari2026, Vanderburg2026}.

By directly comparing the candidate radii (Table \ref{tab:parameters} and \citet{Vanderburg2026}) with the mass-radius evolutionary tracks and including the analysis of STORM 58 presented in \citet{Vanderburg2026}, we find a plausible lower mass of $\sim$0.1$M_\oplus$ for our smallest radii secondaries if assuming a companion cooling age of 0.1\,Myr. We note that the host ages for this sample are likely between 0.5-2\,Myr, but the companions form later and therefore can have substantially younger post-formation cooling ages. Models suggest formation timescales of $\sim0.1-3$\,Myr \citep{2002AJ....124.3404C,2008Icar..198..163B,2013MNRAS.431.3444C,2015A&A...578A..36O,2019A&A...627A.149S,2026arXiv260810409M}, making cooling ages as young as $\sim$0.1\,Myr plausible for the companions in this sample. 
The upper mass bound depends more sensitively on the orbital period: for a 1-day orbital period, a satellite can have a mass as high as $\sim20M_\oplus$, whereas for the cooler 5-day case, the upper mass bound decreases to $\sim12M_\oplus$. Given the uncertain system ages and the rapid evolution of young planets, the individual secondary masses still remain poorly constrained by the observed radius alone.

\subsection{A New Host-Mass and Age Regime of Transiting Secondary Companions}
\label{subsec:new_regime}

Though surveys have been done in the substellar host mass regime \citep{2017MNRAS.464.2687H,2019PASP..131k4401T,2021A&A...645A.100S,2022AJ....163..253T, 2022AJ....164..252T,Limbach2024AJ}, transit surveys have only confirmed secondary transiting companions in the stellar regime \citep{2025PSJ.....6..186C}. 
Of these, the lowest mass host of a transiting system is currently TRAPPIST-1  \citep[$0.089M_\odot$, $93 M_{\mathrm{Jup}}$;][]{2017Natur.542..456G,2018ApJ...853...30V}, and it demonstrates that ultracool dwarfs can host multiple planets in compact system architectures. 
If any of the transit candidates identified in this JWST GO~8155 search are confirmed, they would represent the youngest transiting companions around the lowest-mass host objects known to date, including the first transiting companions to brown dwarf- and planetary-mass hosts.
Pushing towards detecting companions around lower mass hosts can connect the parameter space between small planets (super-Earth and sub-Neptune exoplanets) orbiting late M-dwarfs and the satellites of the Solar System giant planets (such as the Galilean moons).

\begin{figure*}
    \centering
    \begin{subfigure}{0.49\textwidth}
        \centering
        \includegraphics[width=\linewidth]{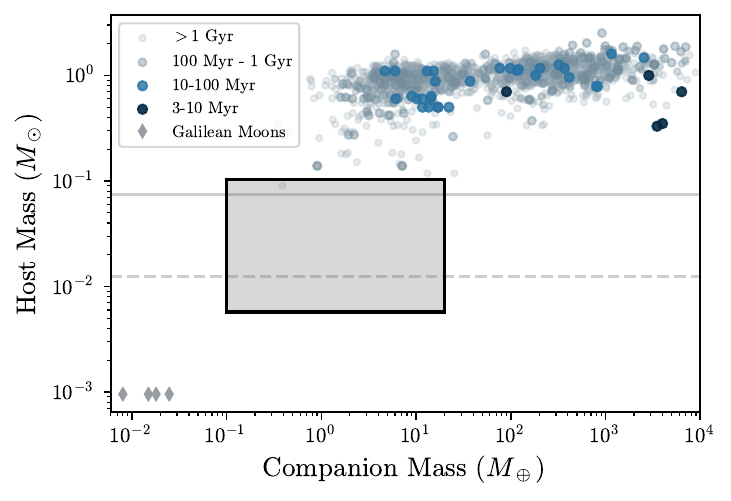}
    \end{subfigure}\hfill
    \begin{subfigure}{0.49\textwidth}
        \centering
        \includegraphics[width=\linewidth]{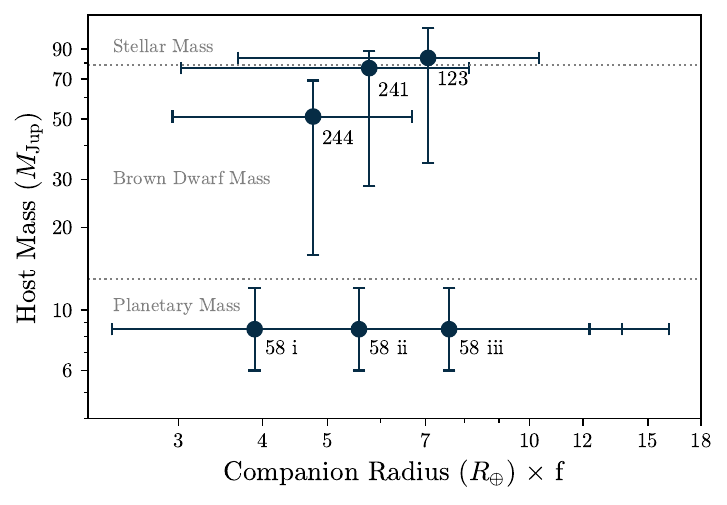}
    \end{subfigure}
    \caption{\textbf{Left:} The current census of young exoplanets organized by host and companion masses. The candidate transit signals from this survey fall within the shaded box and are younger than 3\,Myr (which is currently the youngest known transiting exoplanet). 
    \textbf{Right:} Host mass vs. candidate secondary companion radius. The radii were inferred from transit fits to the F250M light curves without considering dilution \citep[which is expected if IR excess is present in the system][]{Vanderburg2026}. Thus, the true companion radius is the plotted x-axis value multiplied by an unknown dilution correction factor, $f$. } 
    \label{fig:host-companion-masses}
\end{figure*}

The left panel of Figure \ref{fig:host-companion-masses} illustrates this survey's substantial extension of search space into a previously unexplored host-mass to companion-mass regime, reaching host masses well below those of the current population of transiting exoplanets.
Confirmed planets \citep{ps} are colored by age, emphasizing the lack of young exoplanet detections. The youngest transiting planet known to date is TIDYE-1\,b \citep[$\sim3$\,Myr,][]{Barber2024Natur} and it is plotted in addition to four young (3-10\,Myr) confirmed brown dwarf and planet secondary companions to stars detected with direct imaging \citep{2006ApJ...649..894L, 2008A&A...484..281N, 2012A&A...540A..85P,  2014ApJ...787..104C}. Conversely, the candidates in this survey are all younger than 3\,Myr.
The shaded region of Figure \ref{fig:host-companion-masses} displays the plausible parameter space occupied by our JWST GO~8155 transit candidates, based on the calculations in Section \ref{subsec:m-r}. 
The candidate secondary companions have plausible masses in the sub-earth to sub-Neptune regime (Section \ref{subsec:m-r}) and hosts with masses (including one-sigma upper and lower bounds) between 6--10\new{7} $M_{\mathrm{Jup}}$, spanning the planetary-mass to low-mass stellar regime. 

The right panel of Figure \ref{fig:host-companion-masses} displays the host masses and candidate companion radii, measured from the F250M light curves, identified in this program. \new{For STORM 58, which was} observed in both bands, we find that the transit-like event depths are generally larger in the bluer F162M band (see prior discussion on IR excess and other causes of dilution in young systems).\footnote{\new{To clarify,} the STORM 58 companion radii plotted in Figure \ref{fig:host-companion-masses} are smaller than the values reported in \citet{Vanderburg2026} because we only consider the transit depth in F250M, which is not representative of the true radii. \citet{Vanderburg2026} reports a weighted average F250M/F162M depth ratio of 0.73 and we scale the companion radii accordingly.} %
To emphasize that the radii inferred from F250M transit fits may underestimate the true companion radii, we include an unknown dilution correction factor, $f$, such that the true companion radius is $f$ times the measured F250M companion radius (or, equivalently, the dilution corrected depth is $f^2$ times the transit depth). 
We do not note any obvious correlation between host mass and candidate companion radius. However, given the small candidate sample (and the likelihood \new{of} false positives) as well as the strong dependence of the inferred radii on dilution and the rapid early evolution of these young companions, we do not interpret the absence of a trend as any meaningful constraint on the underlying companion population.

\subsection{Young Star Forming Regions Are Advantageous for Transit Searches}
\label{subsec:young_surveys}

\begin{figure*}
    \centering
    \includegraphics[width=0.9\linewidth]{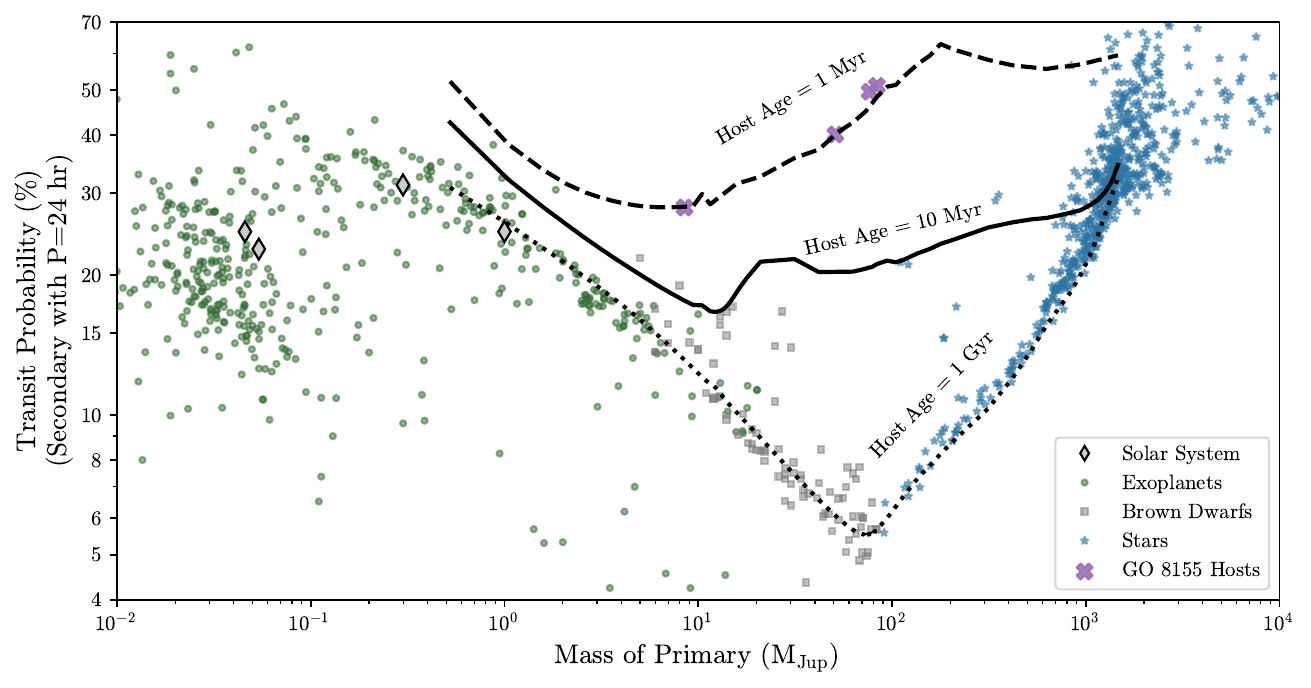}
    \caption{Geometric transit probability for a 24-hr period secondary, adapted from \citet{Limbach2021}. 
    Representative populations are plotted for stars \citep{Parsons_2018, southworth2014debcat}, brown dwarfs \citep{2009AIPC.1094..924G}, and transiting planets with mass estimates \citep{ps}. JWST GO~8155 host objects with candidate transit events (including STORM 58) are shown with purple X's. }
    \label{fig:probabilities}
\end{figure*}

Our visual transit search of the GO~8155 data yielded the discovery of STORM~58 \citep{Ashtari2026,Vanderburg2026} as well as the population of 
\new{flagged events} explored in this work. If any one of these events were confirmed to be transiting companions, it would likely be associated with the lowest mass host object with a transiting secondary companion discovered to date.
The substellar worlds in our sample could be monitored for transits due to their young age; the heat left over from formation of these worlds makes them self luminous, enabling high-precision photometric monitoring.  
Extremely young ages also result in substantially higher transit probabilities due to the inflated radii of the young primary objects and their companions.
Adapted from \citet{Limbach2021} for this program, Figure \ref{fig:probabilities} displays the geometric transit probability of the candidate host objects compared to the larger population of stars, brown dwarfs, and planets with measured mass and radius constraints. Here, we calculate the geometric transit probability for a companion orbiting a primary object (which could be a planet, brown dwarf or star) assuming a 24-hr orbital period for the companion. We do this for both known host (primary) objects as well as for theoretical models of host objects. Black lines show transit probabilities for various modeled host ages \citep{baraffe2018,marley_2018_1309035,2023PASP..135a4401L}.

From Figure \ref{fig:probabilities}, we can see that secondaries orbiting substellar worlds and very low mass stars are 2--10 times more likely to transit at ages of 1\,Myr than 1\,Gyr. 
Thus, young hosts, specifically near the substellar-stellar boundary, offer a much greater opportunity to monitor for transit events \new{and constrain the occurrence rates of secondary and binary companions to substellar worlds. The} increased transit probability can be exploited to search for transits by surveying young star forming regions. The Roman TEMPO survey has been proposed to take advantage of this effect \citep{2023PASP..135a4401L, 2024arXiv240601492S} and could yield up to $\sim70$ satellites transiting brown dwarfs and planetary mass hosts and $\sim150$ exoplanets around very low-mass stars. A limitation of this technique is the satellite formation and disk dispersal timescale within very young clusters, but \citet{2023PASP..135a4401L} finds that it is likely that secondary companions have sufficient time to form, given observations of dust and disk substructure
\citep[e.g.][]{2020A&A...640A..19T, 2020ApJ...902..141S}, which would be further supported if any of the transit candidates from the GO~8155 survey are confirmed.

If even one of the transit candidates in this survey is confirmed, it would demonstrate that searches in the young star forming regions are a viable path to detecting companions transiting substellar worlds, while also probing formation and the demographics of systems at an early stage, before substantial dynamical evolution \citep{2015ApJ...807...44P,2017MNRAS.470.1750I}. 
While the youth of these star forming regions lends itself to favorable transit probabilities, young sources also provide the opportunity to constrain many other phenomena that will prove valuable in characterizing these populations \citep[e.g., substellar flares, dippers, and disks][]{Ju2026,Garza2026,Vanderburg2026}.

\subsection{Signal Interpretation and False-Positive Scenarios}
\label{subsec:interpretation}

With the current dataset, it is impossible to determine whether these transit-like events are produced by secondary companions. Interestingly, we find that \new{visually identified} transit signals can be difficult to distinguish from burst or flaring signatures, which may produce sharp jumps resembling a transit egress; at low SNR, these features can be difficult to disentangle from the underlying host variability. Alternative false positive scenarios could include substructure associated with dipper sources or other sources of variability that can also mimic transit events in the light curves of young objects, making single-transit events challenging to interpret without further observations. Longer baseline observations are required to recover the periodic and repeated uniform transit morphology signals expected for transiting companions.

STORM 196 is an example of a flaring system from this program that reproduces a spurious transit signal. Figure 1 in \citet{Ju2026} plots the full light curve of STORM 196; a transit-like ingress and egress can be seen in Visit 1. The sharp nature of the features could be interpreted as a transit. However, given the asymmetric nature of ingress and egress slopes and depths and the goodness of fit of a flare model, 
this candidate is better described by a flare event. 
When searching for transits in flaring stellar light curves, one can mitigate flare-related false positives by identifying and masking flares with automated algorithms \citep{Feinstein2020,2021FrASS...8..190G,2024AJ....167..210V}. \new{But} distinguishing transit-like events from residual flare structure and source variability becomes difficult \new{without longer observational baselines}. 

\new{Of the visually identified transit-like events,} STORMs 67, 70, 199, 201, 253, and 264 can be interpreted as potential dipper-like objects, characterized by short-timescale ($\sim1-2$ hours) substructure not attributed to flares and/or large-amplitude ($\geq 10\%$) variations in flux over long baselines (e.g., the full baseline of this program) \new{\citep{Garza2026}}. The intermittent transit-like events may correspond to occultation by warped-disk material, accretion streams, or dust clumps/forming satellites \citep{1999A&A...349..619B,2016ApJ...816...69A,2017ApJ...835..168D, 2019MNRAS.484.4260S, 2021ApJ...923...90M}. 
Much longer observations would help distinguish between the transit or dipper status of these targets, as dippers will be quasi-periodic and change in shape and depth between epochs while transits will remain periodic and constant in shape. Additionally, if the transit-like events arise from corotating structures associated with the host's inner disk, they may recur on timescales comparable to the host's rotation period. 

The short duration transit-like events observed in this program occur within the already variable light curves of young hosts\new{, the effects of which we attempt to account for with our matched-filter analysis}. 
Followup of a sufficiently long duration would be able to disentangle scenarios such as (sub)stellar hotspots and dust clumps, which often show up in the light curves of young low-mass stars \citep[e.g.][]{2018AJ....155...63S,2022ApJ...925...75P,2022AJ....163..144G,2024AJ....167...38B,2025ApJ...988L...3B}. Even with detailed followup, the origin of the signals may still remain unconstrained. PTFO 8-8695 (CVSO 30) is a system similar to those observed in this program; it is a young \citep[$\sim3\,\mathrm{Myr}$;][]{2005AJ....129..907B} T Tauri star with repeating, short-period ($\sim0.45$ days) transit-like dips, initially interpreted as a close-in Jupiter-mass companion \citep{2012ApJ...755...42V,2013ApJ...774...53B,2015ApJ...809...42C}. However, even with extensive followup, the nature of these events remains uncertain, as their timing, depth, and morphology have varied over time. Notably, the stellar rotation period is similar to the period of the transit-like events, highlighting the potential for rotationally modulated stellar or circumstellar phenomena to produce transit-like signals. 
Several scenarios have been proposed to explain the observed variability in the case of PTFO 8-8695, including a precessing planet, circumplanetary or circumstellar dust, orbiting material near the corotation radius, starspots, and accretion hotspots \citep{2015ApJ...812...48Y,2020PASJ...72...23T,2020AJ....160...86B,2022MNRAS.511.3487B}.  
For the ONC candidate population presented here, follow-up observations to constrain the characteristic timescales of host variability are therefore important for distinguishing planetary transits from these other astrophysical false-positive scenarios. Further, repeated visits and monitoring over long baselines will be necessary to determine whether the depths, shapes, periods or occurrence of individual events evolve with time, as may be expected for transient structures such as dust clumps. \new{We direct the reader to \citet{Vanderburg2026} for a more detailed discussion of the currently favored exomoon interpretation of STORM 58 over a transiting dust clump scenario. } We note, however, that although several plausible false positive scenarios could explain the observed signals (and it remains possible that none of the transits presented here are of secondary companions) we do not consider rotationally modulated hot spots to be a likely explanation. Specifically, because the candidate events last only a few hours \citep[typically 1-2 orders of magnitude shorter than the inferred host rotation periods][]{McCarthy2026}, it is difficult for a surface feature rotating in and out of view to reproduce the observed short duration dips \citep[except for very unusual architectures like inclined polar spots][]{2015ApJ...812...48Y}.

\section{Conclusion}
\label{sec:conclusions}

We present \new{three} single-transit candidate events \new{with matched-filter significances above $5\sigma$} resulting from the 36 hour GO~8155 NIRCam survey of the Orion Nebula Cluster. However, \new{though the events stand out against the underlying host object variability, we caution that we cannot yet establish whether these single-transit candidates are distinct from the false-positive scenarios in this sample without repeat observations}.
The secondary companion candidates \new{identified in this additional search of the survey's data} orbit young hosts \citep[0.5--2\,Myr][]{Limbach2026} that range from \new{51.0--83.6\,}$M_{\mathrm{Jup}}$. 
If interpreted as transits, the inferred companion radii of the transiting candidates span \new{4.8-7.1}$\,R_\oplus$. But at ages of only $\sim0.5$—$2\,\mathrm{Myr}$ these radii are not representative of the sizes these worlds will have at Gyr ages. Specifically, young proto-terrestrial planets are expected to have large primordial envelopes very early on in their evolution \citep[our earth is thought to have been 10$\times$ its current size during formation;][]{Vanderburg2026}. As a result, the mass/radius relations calibrated using mature exoplanets and Solar System bodies \citep{2017ApJ...834...17C} do not provide reliable mass estimates for these candidates. 
If any of these candidates are confirmed as transiting proto-terrestrial worlds that still retain optically thick primordial H/He envelopes, their radii could be substantially larger (possibly by an order of magnitude) than their eventual mature-planet radii.

No confirmed transiting exoplanet younger than $\sim3\,\mathrm{Myr}$ is currently known \citep{Barber2024Natur}, so a single confirmation of one of these worlds would be an impactful discovery. If that world is indeed proto-terrestrial, it would also provide the first observational window into this regime, enabling tests and anchors to theoretical models of the radii, atmospheres, formation entropies, planetary water inventories/volatile delivery, other initial conditions that shape rocky-planet formation \citep{2021ApJ...909L..22K,2025Natur.648..551M}, and the evolutionary path of Earth-analogs \citep{2023Natur.616..306Y}.
The discoveries would also bridge the gap between the system architectures and demographics of the moon systems of solar system gas giants and the exoplanets of M-dwarfs such as TRAPPIST-1.
\new{While the signals appear in multiple independent light curve extractions and have matched-filter significances above $5\sigma$, the current data does not robustly distinguish between false positive scenarios such as transiting dust clumps or other host variability.} We therefore caution that it remains possible that none ultimately prove to be transits of secondary companions. Future observations of a much longer duration are necessary to confirm or refute these candidates.

\new{
Despite the uncertainty of the candidate transit detections, the absence of eclipsing binaries in our sample allows us to place constraints on the substellar binary fraction. We constrain the binary fraction of short period ($<72$\,hr) equal mass binaries to $f<9\%$ (95.45\% confidence interval). Future transit surveys similar to this program, but of a larger sample, would be required to measure a robust occurrence rate (rather than just an upper limit) and constrain the occurrence of close-in substellar binaries as a function of mass, determining if the occurrence rate trends downward into the planetary-mass regime.

}

\appendix
\section{\new{Light Curves}}
\label{appendix}
\begin{figure}
    \centering
    \includegraphics[width=0.95\linewidth]{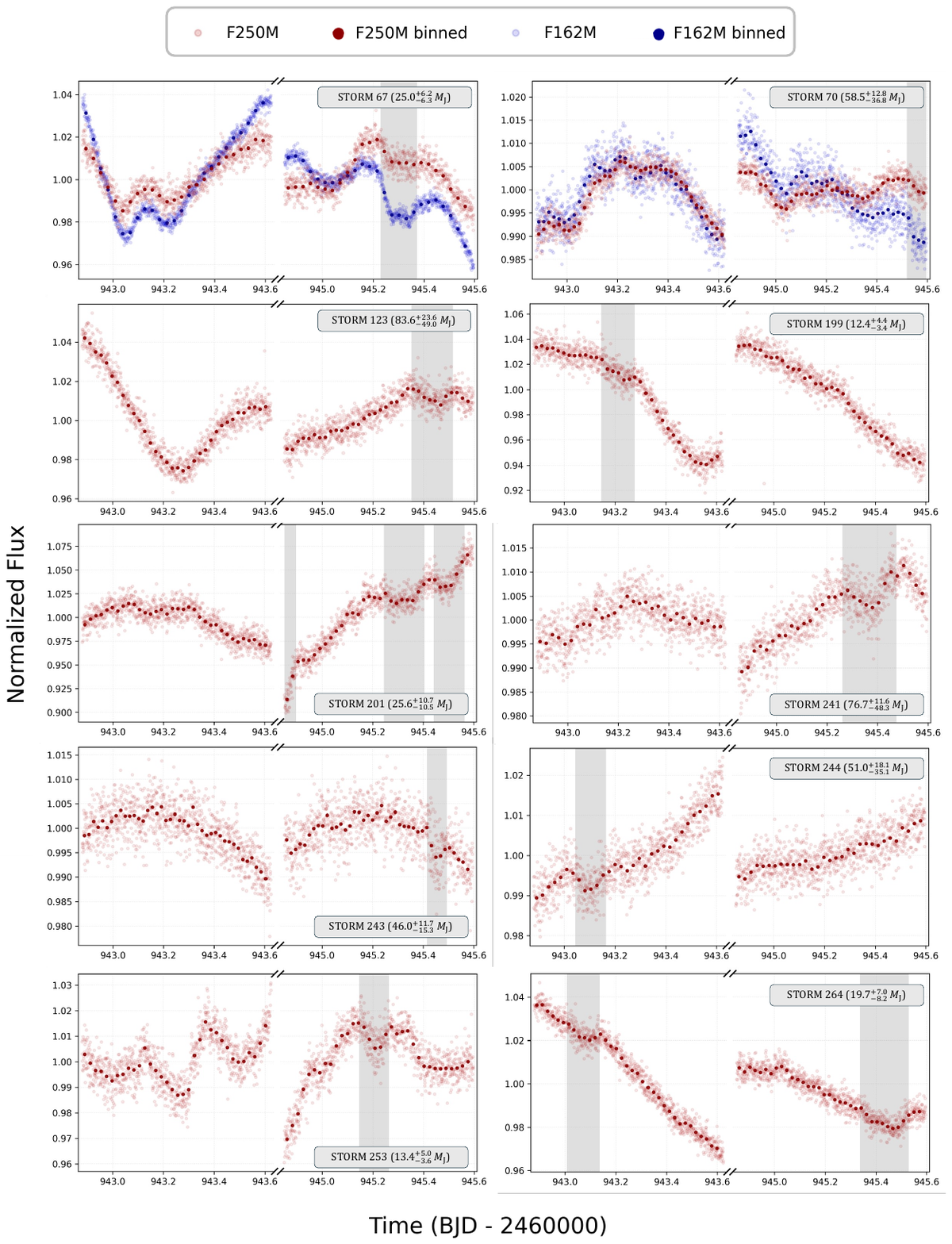}
    \caption{\new{F250M (red) and F162M (blue) JWST light curves of the objects of interest in this paper. The visually identified transit events are highlighted in grey. Note the observational gap of 29.5 hours between visits and the individual y-axis scaling. Offsets between the two visits are not preserved.}}
    \label{fig:all_lcs}
\end{figure}

\new{Figure \ref{fig:all_lcs} displays the full light curves in which the transit-like events were visually identified. The region of interest is shaded in grey. Note the 29.5\,hr gap in observation between visits. }

\begin{acknowledgments}

This material is based upon work where B.K was supported by the National Science Foundation Graduate Research Fellowship Program under Grant No.~DGE 2241144. Any opinions, findings, and conclusions or recommendations expressed in this material are those of the author and do not necessarily reflect the views of the National Science Foundation.
MGB acknowledges support by the NSF Graduate Research Fellowship (DGE-2040435) and the North Carolina Space Grant Graduate Research Fellowship Program. AGBT acknowledges support from the Fannie and John Hertz Foundation and the University of Michigan's Rackham Merit Fellowship Program. AMM acknowledges the support of the European Research Council (ERC) Starting Grant (ExoPEA: 01164652). M.D.F. is supported by an NSF Astronomy and Astrophysics Postdoctoral Fellowship under award AST2303911. LLMs were used to assist with plotting and making proof revisions (e.g, copy-editing) after the scientific text had been drafted by the authors. The authors take responsibility for the entirety of the text.

This work is based on observations made with the NASA/ESA/CSA James Webb Space Telescope. The data presented in this paper were obtained from the Mikulski Archive for Space Telescopes (MAST) at the Space Telescope Science Institute. The specific GO~8155 observations analyzed can be accessed via \dataset[https://doi.org/10.17909/96w0-ds39]{https://doi.org/10.17909/96w0-ds39}. GTO~1256 JWST/NIRCam archival imaging of the ONC was used for supplemental photometry and can be accessed via \dataset[https://doi.org/10.17909/qb1v-fc62]{https://doi.org/10.17909/qb1v-fc62}.  STScI is operated by the Association of Universities for Research in Astronomy, Inc., under NASA contract NAS5–26555. Support to MAST for these data is provided by the NASA Office of Space Science via grant NAG5–7584 and by other grants and contracts. These observations are associated with program GO\,\#8155. Support for program GO\,\#8155 was provided by NASA through a grant from the Space Telescope Science Institute, which is operated by the Association of Universities for Research in Astronomy, Inc., under NASA contract NAS 5-03127. 
This research has made use of the NASA Exoplanet Archive, which is operated by the California Institute of Technology, under contract with the National Aeronautics and Space Administration under the Exoplanet Exploration Program.

\end{acknowledgments}

\new{

\section*{Data Availability} The source catalog, sky positions, and unsaturated light curves
produced by this survey are available on Zenodo at \dataset[doi.org/10.5281/zenodo.24443008]{https://doi.org/10.5281/zenodo.24443008}.

}

\facilities{\it JWST}

\software{
{\tt astro.py} \citep{2013A&A...558A..33A, 2018AJ....156..123A, 2022ApJ...935..167A}, 
{\tt batman} \citep{2015PASP..127.1161K},  
{\tt celerite2 }\citep{celerite1, celerite2}, 
{\tt corner.py} \citep{2016JOSS....1...24F}, 
{\tt dynesty} \citep{2020MNRAS.493.3132S}, 
{\tt emcee} \citep{2013PASP..125..306F},
\texttt{Eureka!} \citep{Bell2022},
ExoCTK \citep{2021zndo...4556063B},
{\tt Matplotlib} \citep{2007CSE.....9...90H}, 
{\tt numpy.py} \citep{2020NumPy-Array},
{\tt pandas} \citep{2020zndo...3715232R},
{\tt SAOImage DS9} \citep{2000ascl.soft03002S}
}

\bibliography{sample701}{}
\bibliographystyle{aasjournalv7}

\end{document}